\documentclass[reprint,
superscriptaddress,
amsmath,
amssymb,
aps,
pra,
longbibliography,
]{revtex4-2}

\usepackage{braket}
\usepackage{graphicx}
\usepackage{booktabs}
\usepackage[normalem]{ulem} 
\usepackage[dvipsnames]{xcolor}

\newcommand{\bluesout}{%
  \bgroup
  \markoverwith{\textcolor{blue}{\rule[0.5ex]{2pt}{0.4pt}}}%
  \ULon
}

\usepackage{upgreek}

\usepackage[caption=false]{subfig} 
\usepackage{ragged2e} 
\DeclareCaptionJustification{justified}{\justifying}
\usepackage[colorlinks=true, allcolors=blue]{hyperref}

\begin{document}

\title{Fast, High-Fidelity Qubit State Preparation and Measurement}
\author{Jiaxiang Wang}
\author{Steven A. Diaz}
\author{Zachary J. Wall}
\author{Michael Bareian}
\author{Elijah Mossman}
\author{Wesley C. Campbell}
\author{Eric R. Hudson}

\affiliation{Department of Physics and Astronomy, University of California Los Angeles, Los Angeles, CA, USA}
\affiliation{Challenge Institute for Quantum Computation, University of California Los Angeles, Los Angeles, CA, USA}
\affiliation{Center for Quantum Science and Engineering, University of California Los Angeles, Los Angeles, CA, USA}

\date{\today} 
\begin{abstract}

State preparation and single-shot readout of a trapped $^{133}\mathrm{Ba}^{+}$ qubit is demonstrated in $354\,\upmu \mathrm{s}$ with an average infidelity of $\left(5.3^{+1.1}_{-0.9}\right)\times 10^{-5}$ 
without employing motional ground-state cooling techniques.
Hyperfine-resolved optical pumping prepares the ion in one of the two qubit states with an infidelity of $\left(7^{+7}_{-3}\right)\times 10^{-6}$ in $10\,\upmu\mathrm{s}$, achieving a 350-fold speedup over the previous trapped-ion fidelity benchmark.
Four sequentially optimized, optical pulses shelve a Doppler-cooled ion into a metastable state with high fidelity, enabling reliable discrimination between the two qubit states with only $300\,\upmu \mathrm{s}$ of laser-induced fluorescence detection.
This technique furnishes rapid, high-fidelity preparation and readout of this leading ion species even in the presence of hundreds of motional phonons.
\end{abstract}

\maketitle

\textit{Introduction.} Trapped-ion qubits have demonstrated the highest-fidelity single-qubit gates~\cite{Smith2025}, two-qubit gates~\cite{Hughes2025}, and state preparation and measurement (SPAM)~\cite{An2022}.
At the system level, trapped-ion processors have achieved the highest circuit fidelities in recent cross-platform benchmarks while executing comparatively large circuits~\cite{Proctor2026,Moses2023}.
Notably, trapped-ion processors have demonstrated below-threshold quantum error correction (QEC), with approximately twelvefold suppression of logical memory errors for each increase of two in code distance~\cite{Lavasani2026}.
This suppression already incorporates ancilla qubits and repeated syndrome extraction, but it comes at the cost of substantial resource overhead and long circuit durations that expose idling data qubits to memory errors~\cite{Campbell2017,Ryan2021W}. 

To date the highest-fidelity SPAM demonstrations have operated on millisecond timescales~\cite{Christensen2020,Ransford2021,An2022}. 
This duration limits the rate at which error syndromes can be extracted during QEC, prolonging the correction cycle and constraining the overall speed of the fault-tolerant quantum operation~\cite{Ryan2021W}. 
Slow ancilla reinitialization can also increase the number of qubits needed to sustain repeated rounds of syndrome extraction~\cite{DeCross2023}. 
As such, realizing fast, high-fidelity operations that reduce QEC cycle times and limit the accumulation of memory errors is essential for achieving scalable fault-tolerant quantum computing.

The atomic structure of $^{133}\mathrm{Ba}^{+}$ is particularly well suited to meet these requirements~\cite{Hucul2017,Boguslawski2023,Vizvary2024}. The simple $I=1/2$ hyperfine structure enables rapid preparation of the $\ket{6\,{}^{2}\mathrm{S}_{1/2},F=0}$ state via frequency-selective optical pumping without the need for precise polarization control. Further, the qubit is encoded in a pair of magnetically insensitive hyperfine clock states, enabling high-fidelity coherent control.
The metastable ${5}\,{}^{2}\mathrm{D}_{5/2}$ manifold is sufficiently long-lived to suppress decay during fluorescence detection, and remains directly addressable on the $1762\,\mathrm{nm}$ electric-quadrupole ($E2$) transition with modest optical power~\cite{Auchter2014}. Together, these features position $^{133}\mathrm{Ba}^{+}$ for fast, high-fidelity SPAM.
Moreover, with the exception of 1762~nm, the laser wavelengths required for all qubit operations are compatible with a common waveguide cross section, providing a natural path toward scaling quantum information processing via integrated photonic control~\cite{klawson2026}.
This favorable atomic structure has contributed to the adoption of $^{133}\mathrm{Ba}^{+}$ in commercial trapped-ion quantum computing platforms~\cite{tham2026}.

Here, we demonstrate the highest reported, SPAM fidelity across any qubit modality, with an average infidelity of $5(1) \times 10^{-5}$ in 354~$\upmu\mathrm{s}$~\cite{An2022}. State initialization requires only $10\,\upmu\mathrm{s}$, a 350-fold speedup over the previous highest-fidelity trapped-ion demonstration~\cite{An2022}, with a SPAM infidelity of $7(5)\times10^{-6}$, limited by off-resonant scattering. For the other qubit state, the SPAM infidelity is $1.0(2)\times10^{-4}$, limited by the microwave $\pi$ pulse fidelity.
The total SPAM duration is more than an order of magnitude shorter than the previous benchmark \cite{An2022}; it is dominated by the $300\,\upmu\mathrm{s}$ of fluorescence detection, which is determined by the photon collection efficiency and is not a fundamental limit.
The preparation and detection errors of both qubit states are characterized using rapid optical pumping, coherent state transfer, electron shelving, and fluorescence detection.  
The resulting protocol combines state-of-the-art fidelity with the low latency required for repeated ancilla preparation and readout in QEC.

\begin{figure}
    \centering
    \includegraphics[width=1\linewidth]{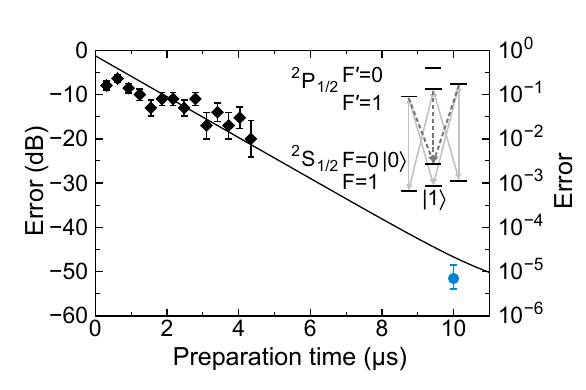}
    \caption{
    State preparation of $\ket{0}$ in $^{133}\mathrm{Ba}^{+}$. The error plotted is the population not in $\ket{0}$ as a function of the on resonance optical pumping duration at $s_0 = 0.07$, shown as black diamonds, and the gray curve shows the theoretical prediction.
    The light blue point at the lower right shows the measurement result at the state preparation time used for the presented SPAM data. Inset: State-preparation scheme~\cite{Olmschenk2007}, with optical pumping transitions shown in light and dark gray. Transitions that leave the population in $\ket{0}$ are shown in dark dashed gray. 
    }
    \label{fig:ion}
\end{figure}

\frenchspacing
\textit{Experimental description.} A single $^{133}\mathrm{Ba}^{+}$ ion is confined in a segmented four-blade Paul trap with radial and axial secular frequencies of $\omega_{\mathrm r}/2\pi\approx2~\mathrm{MHz}$ and $\omega_{z}/2\pi\approx1~\mathrm{MHz}$. A $4.779(5)~\mathrm{G}$ vertical magnetic field defines the quantization axis, while two auxiliary coils compensate for residual contributions. Further details of the experimental apparatus are given in Ref.~\cite{Zach2026}. 
The qubit is encoded in $\ket{0}\equiv\ket{6\,{}^{2}\mathrm{S}_{1/2},F=0,m_F=0}$ and $\ket{1}\equiv\ket{6\,{}^{2}\mathrm{S}_{1/2},F=1,m_F=0}$, as shown in the inset of Fig.~\ref{fig:ion}. 
Each experimental trial begins with Doppler cooling using $493\,\mathrm{nm}$ light on the $6\,{}^{2}\mathrm{S}_{1/2} \leftrightarrow 6\,{}^{2}\mathrm{P}_{1/2}^o$ transition and $650\,\mathrm{nm}$ light to repump the population from the $5\,{}^{2}\mathrm{D}_{3/2}$ manifold, closing the cooling cycle.  

\textit{State preparation.} Following Doppler cooling, the $\ket{0}$ state is prepared by optically pumping population from the $F=1$ sublevels of the $6\,{}^{2}\mathrm{S}_{1/2}$ manifold into the $F=0$ state for $10~\upmu\mathrm{s}$. The ion is illuminated with $493\,\mathrm{nm}$ light whose polarization has multiple components relative to the magnetic field to drive the $6\,{}^{2}\mathrm{P}_{1/2}^o\, , F'=1 \leftarrow  6\,{}^{2}\mathrm{S}_{1/2}\, ,F=1$  transition, together with $650\,\mathrm{nm}$ repumping light. To enhance the optical pumping rate, the $493\,\mathrm{nm}$ light is shifted from its Doppler-cooling detuning of around $-\Gamma/2$ onto resonance, where $\Gamma$ is the total decay rate of $6\,{}^{2}\mathrm{P}_{1/2}^o\,$ level. The population in $\ket{0}$ approaches its steady-state value exponentially with a time constant $\tau < 1~\upmu\mathrm{s}$, as shown in Fig.~\ref{fig:ion}.

The $\ket{1}$ state is prepared by first initializing $\ket{0}$ and then applying a microwave $\pi$ pulse on the $\ket{0}\leftrightarrow\ket{1}$ qubit transition. The microwave field is delivered through a horn antenna outside the vacuum chamber, with a resonant Rabi frequency of $\Omega_{\mu}/2\pi = 18.5~\mathrm{kHz}$, corresponding to a $\pi$-pulse duration of $t_{\pi,\mu}=27~\upmu\mathrm{s}$.

\begin{figure}
    \centering
    \includegraphics[width=1\linewidth]{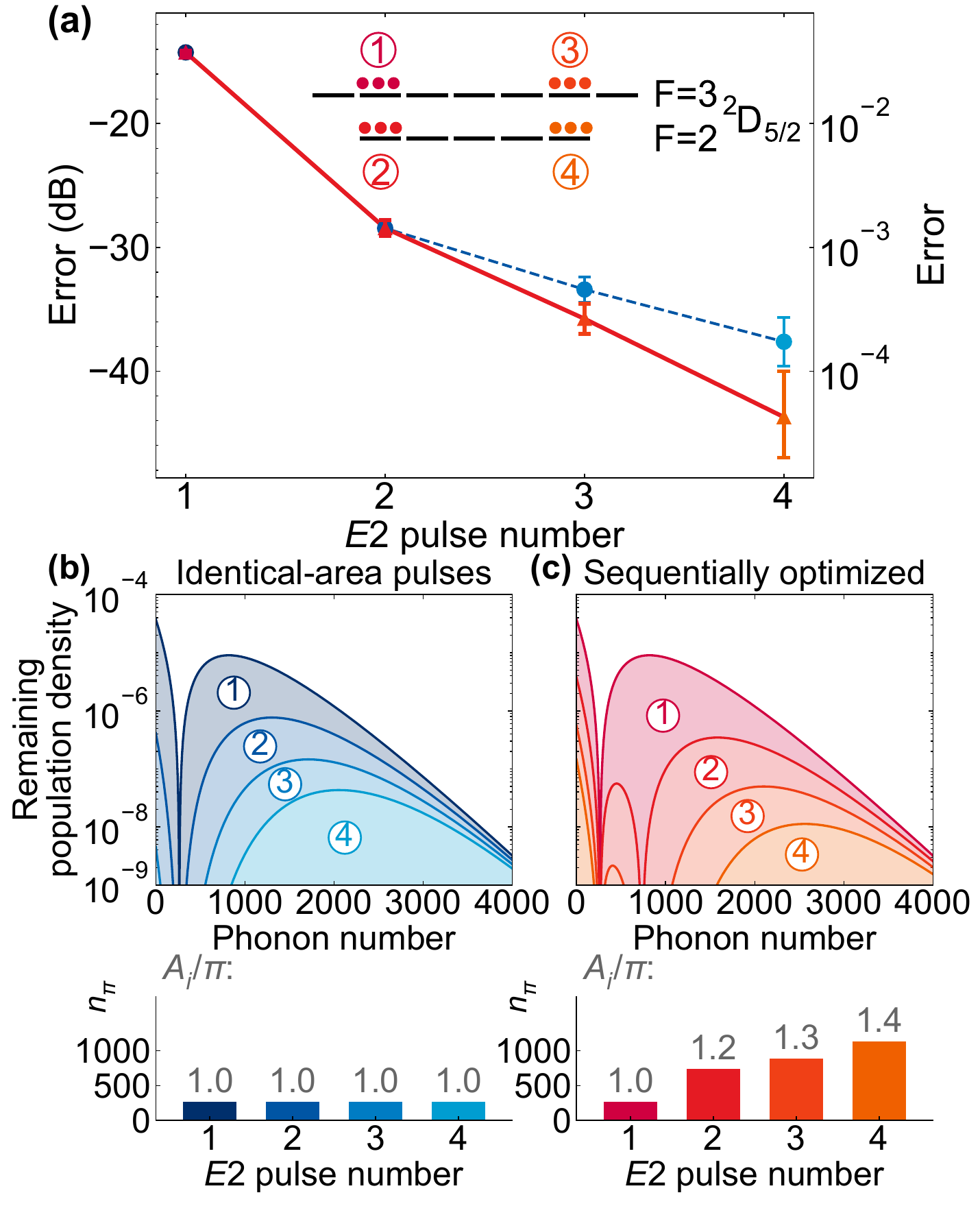}
    \caption{(a) 
    Experiment: measured electron-shelving infidelity for the cabinet shelving sequence. Blue circles show measured infidelity using identical-area pulses that are each optimized on a thermal initial motional state.  Red triangles show the same but for pulses that are optimized to transfer only the residual population after the preceding pulses, which we refer to as sequentially optimized. The inset shows the four levels to which population is shelved. (b,c) Model: calculated motional state distributions for population remaining in $\ket{1}$ as shelving is performed for: (b) identical-area pulses, (c) sequentially optimized pulses.  The initial thermal state ($28\,\mathrm{mK}$) and state after the first pulse are identical in both, the latter showing full depletion centered at Fock index $n_{\pi,1}=258$.  (c) compared to (b) shows that increasing the second pulse's area does a better job of transferring what remains, and so forth for later pulses. The lower bar-chart panels in (b) and (c) show the Fock index for which the corresponding pulses would produce a perfect $\pi$ rotation ($n_{\pi,i}$). The gray labels above the bars give the pulse areas $A_i/\pi$ relative to the first pulse.
   }
    \label{fig:cabinet_shelving}
\end{figure}

\textit{Shelving.} 
State-dependent electron shelving is implemented using four successive pulses of the $1762\,\mathrm{nm}$ light that transfer population on an $E2$ transition from $\ket{1}$ to the metastable $5\,{}^{2}\mathrm{D}_{5/2}$ manifold, whose lifetime is $30.1(4)\,\mathrm{s}$ \cite{Zhang2020}, placing population in a state that scatters very few photons when illuminated by the cooling light~\cite{Nagourney1986, An2022,Benhelm2008, Zhang2020}. 
Each $E2$ pulse addresses a distinct Zeeman sublevel of the $5\,{}^{2}\mathrm{D}_{5/2}$ manifold, corresponding to the four states with $m_F=\pm2$ (inset in Fig.~\ref{fig:cabinet_shelving}(a)), a multi-pulse procedure known as cabinet shelving~\cite{An2022}. 
The shelving states are selected to minimize accidental deshelving through unintended transitions (see Supplemental Material Sec.~\ref{sec:shelving}).

To ensure optimal shelving without ground-state cooling, it is important to account for the motional dependence of the $E2$ transition Rabi frequency.  
In particular, if the population transfer of the first $E2$ pulse is set to the single-pulse optimum, the remaining, unshelved $\ket{1}$ population is biased toward motional states that are inefficiently transferred by that pulse.  
Thus, instead of using four pulses with identical pulse areas (i.e.\ pulse area after accounting for varying transition moments, cf. Fig.\ \ref{fig:cabinet_shelving}(b)), empirical, \emph{sequential} optimization of the $i$th pulse is performed for shelving of the population left after pulses $1$ through $i-1$ (cf. Fig.\ \ref{fig:cabinet_shelving}(c)).  
Fig.\ \ref{fig:cabinet_shelving}(a) shows the measured difference between using identical-area (blue) and sequentially optimized (red) $E2$ pulses for shelving. 
In principle, global optimization of the four-pulse set should further improve the overall shelving fidelity; however, given that sequential optimization reached the limit set by the $\ket{1}$ state preparation infidelity, the large number of experiments required to perform empirical, four-dimensional optimization was not justified (see Supplemental Material Sec.~\ref{sec:shelving}).

\textit{State-dependent fluorescence detection.} 
Qubit readout is performed by applying laser-cooling light for $300~\upmu\mathrm{s}$. Population in $\ket{0}$ undergoes repeated photon scattering within the closed fluorescence cycling manifold, producing a bright outcome, while population transferred from $\ket{1}$ to the metastable $5\,{}^{2}\mathrm{D}_{5/2}$ manifold remains dark. 
The timing of the complete SPAM sequence is summarized in Table~\ref{tab:time}.
\begin{table}[ht]
    \centering
    \caption{Active SPAM duration for preparation of \(\lvert0\rangle\). The microwave $\pi$ pulse, shown in parentheses, is applied only when \(\lvert1\rangle\) is prepared and is excluded from the total.}
    \begin{tabular*}{\columnwidth}
    {@{\extracolsep{\fill}}lr}
        \toprule
        \textbf{Operation} & \textbf{Time ($\upmu$s)} \\
        \midrule
        State Preparation of \(\ket{0}\)     & 10 \\
        Microwave $\pi$ Pulse   & (27) \\
        Four $E2$-transition Pulses     & 44 \\
        Laser-Induced Fluorescence         & 300 \\
        \midrule
        \textbf{Total}           & \textbf{354} \\
        \bottomrule
    \end{tabular*}
\label{tab:time}
\end{table}

\textit{Results and discussion.} To characterize the SPAM fidelity, $301{,}000$ measurements were collected for each of the two qubit states, corresponding to a total of $602{,}000$ completed SPAM trials.
Before data acquisition, $\approx 10^4$ calibration trials were performed per state to establish photon-count thresholds for state discrimination and pre-state-preparation Doppler-cooling fluorescence. 
During acquisition, state-preparation trials were repeated if the \emph{preceding} Doppler-cooling fluorescence fell outside the predefined acceptance range. 
No data were discarded or flagged based on measurements obtained \emph{after} state detection, consistent with the assumption that repeated state detection would likely incur substantial overhead in a practical algorithmic setting.
The state-detection outcomes are classified using a simple threshold of $N_\mathrm{th} = 10.5$, fixed prior to data acquisition~\cite{Sotirova2024}.  
Events with $N> N_{\mathrm{th}}$ detected photons are classified as bright, and those with $N< N_{\mathrm{th}}$ as dark.
A prepared $\ket{0}$ state is correctly identified if the detection outcome is bright, and misidentified if it is dark, whereas the opposite holds for a prepared $\ket{1}$ state. 
The corresponding SPAM errors are $\epsilon_0 = \sum_{N< N_{\mathrm{th}}} P(N\mid\ket{0})$ for a $\ket{0}$ preparation and $\epsilon_1 = \sum_{N> N_{\mathrm{th}}} P(N\mid\ket{1})$ for a $\ket{1}$ preparation,
where $P(N\mid\ket{0})$ and $P(N\mid\ket{1})$ are the measured probabilities with photon counts $N$. 
For equally weighted input states, the average
SPAM infidelity is $\epsilon_{\mathrm{avg}}=(\epsilon_0+\epsilon_1)/2$.

\begin{figure}
    \centering
    \includegraphics[width=1\linewidth]{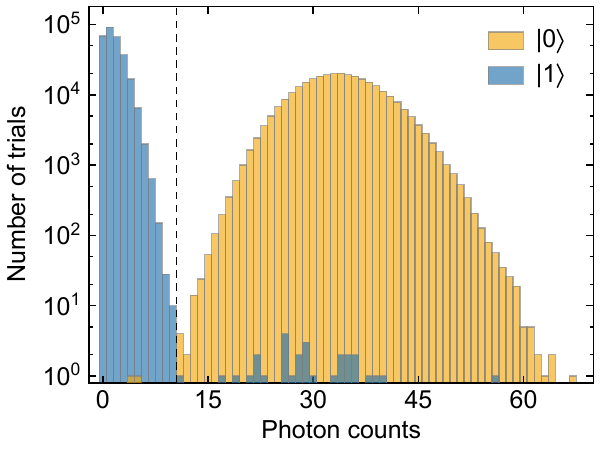}
    \caption{Photon-count distributions for determining SPAM fidelity. Counts $N$ are accumulated over \(300\,\upmu\mathrm{s}\). Blue and gold denote target \(\ket{1}\) and \(\ket{0}\) state preparations, respectively. The dashed line indicates the threshold: \(N>10.5\) is classified as bright and \(N<10.5\) as dark.}
    \label{fig:SPAM}
\end{figure}

With the data shown in Fig.~\ref{fig:SPAM}, single-threshold discrimination gives
\begin{align*}
    \epsilon_0
      &= \left(7^{+7}_{-3}\right)\times 10^{-6}
      \hspace{6.4mm}= -52(3)\,\mathrm{dB},\\
    \epsilon_1
      &= \left(1.0^{+0.2}_{-0.2}\right)\times 10^{-4}
     \hspace{1.4mm}= -40(1)\,\mathrm{dB},\\
    \epsilon_{\mathrm{avg}}
      &= \left(5.3^{+1.1}_{-0.9}\right)\times 10^{-5}
      \hspace{1.4mm}= -43(1)\,\mathrm{dB}.
\end{align*}
Uncertainties are reported as 68\% Wilson score confidence intervals and $x$ is expressed in decibels ($\mathrm{dB}$) using $10\log_{10}(x)$. 

\textit{State preparation and measurement error.} 
The SPAM error budget is summarized in Table~\ref{tab:error_budget}.
While it may in some contexts be helpful to consider the microwave transfer error as a gate error and remove it from SPAM error (which in this case would yield a SPAM infidelity $\epsilon_\mathrm{avg}' = 3(1)\times10^{-5}$), the established convention is to include it~\cite{Ransford2021,An2022,Leu2024}, a practice that we follow here.
The SPAM infidelity sources are asymmetric between the two qubit states.
For the \(\ket{0}\) state, the dominant physical error source is off-resonant excitation during state initialization.
For the \(\ket{1}\) state, the dominant error source is the microwave-driven state transfer, which gives $5(2)\times10^{-5}$ error. 
This infidelity primarily results from residual population in the $\ket{0}$ state after the microwave rotation, with leakage into other Zeeman sublevels measured to be below $1\times10^{-5}$.

Below we estimate the size of the expected errors, beginning with optical pumping.
The fidelity of the $\left|0\right\rangle$ state preparation is ultimately limited by off-resonant excitation from the $F=0$ ground state. 
For pump light containing all three spherical polarization components in the quantization frame ($\sigma^{\pm}$ and $\pi$) and a resonant saturation parameter $s_0=0.07$, the calculated state preparation infidelity is $\epsilon_{\mathrm{sp}}=5.6\times10^{-6}$ (see Supplemental Material Sec.~\ref{sec:state_prep_expression}). 
Stronger pumping shortens the preparation time, but as the resonant transition saturates, off-resonant excitation out of $\ket{0}$ becomes more likely, which reduces the steady-state preparation fidelity.

The $6\,{}^{2}\mathrm{P}^{o}_{1/2},\,F'=1 \;\leftarrow\; 6\,{}^{2}\mathrm{S}_{1/2},\,F=1$ transition is driven directly with the laser's carrier rather than an EOM-generated sideband to avoid the additional off-resonant excitation associated with an unused carrier.
In contrast, the $650 \,\mathrm{nm}$ repumping light is operated above saturation to accelerate population recycling from the $5\,{}^{2}
\mathrm{D}_{3/2}$ manifold without a comparable penalty to the preparation fidelity. 
With a $493 \,\mathrm{nm}$ saturation parameter of $s_0= 0.07$ and an optical pumping duration of $t_{\mathrm{OP}}=10\,\upmu\mathrm{s}$, a preparation infidelity of $\epsilon_{0,\mathrm{prep}}=7(5)\times10^{-6}$ is measured, consistent with the calculated result.

\begin{table}[t]
\centering
\caption{Error budget for the $|0\rangle$ and $|1\rangle$ states. Only errors larger than $10^{-6}$ are listed. The $|1\rangle$ state inherits the state preparation error of $|0\rangle$ through the $|0\rangle \rightarrow |1\rangle$ transfer. The transfer error is measured with sequences of phase-randomized $\pi$ pulses (see text).}
\label{tab:error_budget}
\begin{tabular*}{\columnwidth}{@{\extracolsep{\fill}}lcc@{}}
\toprule
\textbf{Error Source} &
\multicolumn{2}{c}{\textbf{Error} ($\times 10^{-5}$)} \\
& $|0\rangle$ & $|1\rangle$ \\
\midrule
State preparation $|0\rangle$ & 0.6 & 0.6 \\
$|0\rangle \rightarrow |1\rangle$ transfer & --- & $5 \pm 2$ \\
Four-pulse $E2$ shelving & --- & $2$ \\
${5}^2\mathrm{D}_{5/2}$ spontaneous decay & --- & 1 \\
Discrimination &  0.8 &  0.8 \\
\midrule
Subtotal (Estimates) & $1$ & $9 \pm 2$ \\
\textbf{Average (Estimates)} &
\multicolumn{2}{c}{$5 \pm 1$} \\
\bottomrule
\end{tabular*}
\end{table}

Preparation of the $|1\rangle$ state requires a microwave $\pi$ pulse, whose fidelity is sensitive to fluctuations in both the qubit resonance frequency and microwave power.
Shifts are observed, using Ramsey spectroscopy, in the qubit resonant frequency of, on average, 2~Hz over 24 hours. 

Fractional changes in microwave power of up to 2\% over several hours have been observed, corresponding to fractional changes in Rabi frequency of up to 1\%.
The corresponding population-transfer error is estimated to be
$\epsilon_\pi \approx \frac{\pi^2}{16}\delta_P^2 = 2.5\times10^{-4}$,
where $\delta_P$ denotes the relative change in microwave power (see Supplemental Material Sec.~\ref{sec:mw}). To suppress this error, we calibrate the amplitude of the microwave by applying $n$ consecutive $\pi$ pulses followed by a final $\pi/2$ pulse, where the final $\pi/2$ pulse converts the small pulse-area errors that accumulate over successive $\pi$ pulses into a first-order population change. 
$n$ is progressively increased from 1 to 256 and the amplitude is adjusted until the measured population is approximately $0.5$ for all tested sequence lengths~\cite{Smith2025}. Following calibration, the population-transfer fidelity is characterized using sequences of phase-randomized microwave $\pi$ pulses~\cite{Smith2025,Kelly2014,Nikolov2023}.
The errors from photon count distribution overlap and shelving are calculated to be $8\times10^{-6}$ and $2\times10^{-5}$, respectively (see Supplemental Material Sec.~\ref{sec:shelving}).
From the increase in the incorrect-outcome probability with sequence length, a population-transfer error per $\pi$ pulse of $5(2)\times10^{-5}$ is inferred (see Supplemental Material Sec.~\ref{sec:mw}). 
During SPAM measurements, microwave power drift and magnetic field drift between calibrations are estimated to contribute $3\times10^{-6}$ and $8\times10^{-6}$, respectively, to the dark-state infidelity. 
These additional contributions are expected to make the dark-state infidelity larger than that of microwave population transfer alone.

For a \(5\,{}^{2}\mathrm{D}_{5/2}\) lifetime of $30.1(4)\,\mathrm{s}$~\cite{Zhang2020}, the probability of spontaneous decay during the \(300\,\upmu\mathrm{s}\) detection interval is \(7\times10^{-6}\).
This estimate accounts for decays that occur too late in the detection interval for the photon count to exceed the threshold.

\textit{Conclusions.}  In this work, we demonstrate high-fidelity state initialization and fast single-shot readout, addressing both the fidelity and latency challenges of repeated QEC in trapped-ion processors~\cite{Sotirova2024}.
Using a pair of hyperfine clock states in $^{133}\mathrm{Ba}^{+}$, we achieve an average SPAM infidelity of $\left(5.3^{+1.1}_{-0.9}\right)\times 10^{-5}$ in $354\, \upmu\mathrm{s}$, corresponding to the highest reported fidelity for any qubit. State preparation alone takes $10\, \upmu\mathrm{s}$, 350 times faster than the previous trapped-ion fidelity benchmark. 
Both the speed and the fidelity originate in the level structure of the ion.
The nuclear spin of $I=1/2$ provides a nondegenerate $F=0$ ground state, which optical pumping prepares rapidly via frequency selectivity, without the polarization purity or multistep pumping that $I>1/2$ ions require~\cite{Harty2014,Leu2024}. The metastable $5\,{}^{2}\mathrm{D}_{5/2}$ provides a long-lived manifold for high-fidelity state readout, with cabinet shelving pulses sequentially optimized to address bias towards motional states that are inefficiently transferred by shelving pulses with the same pulse area, maintaining high-fidelity readout even at motional occupations of hundreds of phonons. 
Although \emph{heralded} protocols have reached lower SPAM infidelities~\cite{Sotirova2024}, our approach achieves fast, high-fidelity SPAM without discarding trials, making it well suited to repeated QEC cycles.

Neither the error nor the duration is at a fundamental limit.
Better calibration and stabilization of the microwave state-transfer $\pi$ pulses~\cite{Smith2025} offer a route to errors below $10^{-5}$.
The duration is dominated by fluorescence detection, during which the shelved state can decay.
Our current total system photon collection efficiency is $0.6\%$.
Increasing this efficiency, for example with superconducting nanowire detectors in a cryogenic trap~\cite{Hampel2023,crain2019}, would improve both the speed and fidelity, and bring detection times below $50\,\upmu\mathrm{s}$ within reach~\cite{hartsell2026}. 
This combination matters most in protocols that repeatedly prepare and measure ancilla qubits~\cite{negnevitsky_repeated_2018,Ryan2021W,main_distributed_2025}, where SPAM errors and delays accumulate, and in quantum metrology, where they limit sensitivity~\cite{schmitt_optimal_2021}.
Because its visible and infrared transitions also suit surface-electrode traps with integrated photonics, $^{133}\mathrm{Ba}^{+}$ offers a path to maintaining fast, high-fidelity performance in scalable processors~\cite{klawson2026}.

\textit{Acknowledgments.} This work was supported in part by the Army Research Office grant W911NF-20-1-0037 and National Science Foundation grants PHY-2207985, PHY-2207546, PHY-2607831, and OMA-2016245.  The authors acknowledge helpful discussions with Paul Hamilton and Anthony Ransford.

\bibliography{ref}
\clearpage
\onecolumngrid
\section*{Supplemental Material}\label{sec:suppl}
\subsection{Pulse sequence}
\label{sec:pulse}
The experimental pulse sequence is controlled primarily by transistor-transistor logic (TTL) signals generated by an ARTIQ control system, which gates the RF drives to acousto-optic modulators (AOMs) and electro-optic modulators (EOMs).

During cooling, the $493\,\mathrm{nm}$ and $650\,\mathrm{nm}$ beams are independently switched using AOMs, while EOM sidebands address the relevant hyperfine transitions. 
For optical pumping into $|0\rangle$, the $493\,\mathrm{nm}$ EOM sideband driving the $6\,{}^{2}\mathrm{P}^{o}_{1/2},\,F'=1 \;\leftarrow\; 6\,{}^{2}\mathrm{S}_{1/2},\,F=0$ transition is disabled using a TTL signal controlling a Windfreak SynthHD RF synthesizer and a Pasternack PE71S6234 absorptive single-pole-single-throw (SPST) PIN-diode switch. 
The remaining $493\,\mathrm{nm}$ carrier drives the optical-pumping transitions. 
The $650\,\mathrm{nm}$ repumping beam is enabled using the same AOM tone as during cooling.

\begin{figure}[htbp]
    \centering
    \includegraphics[width=0.8\linewidth]{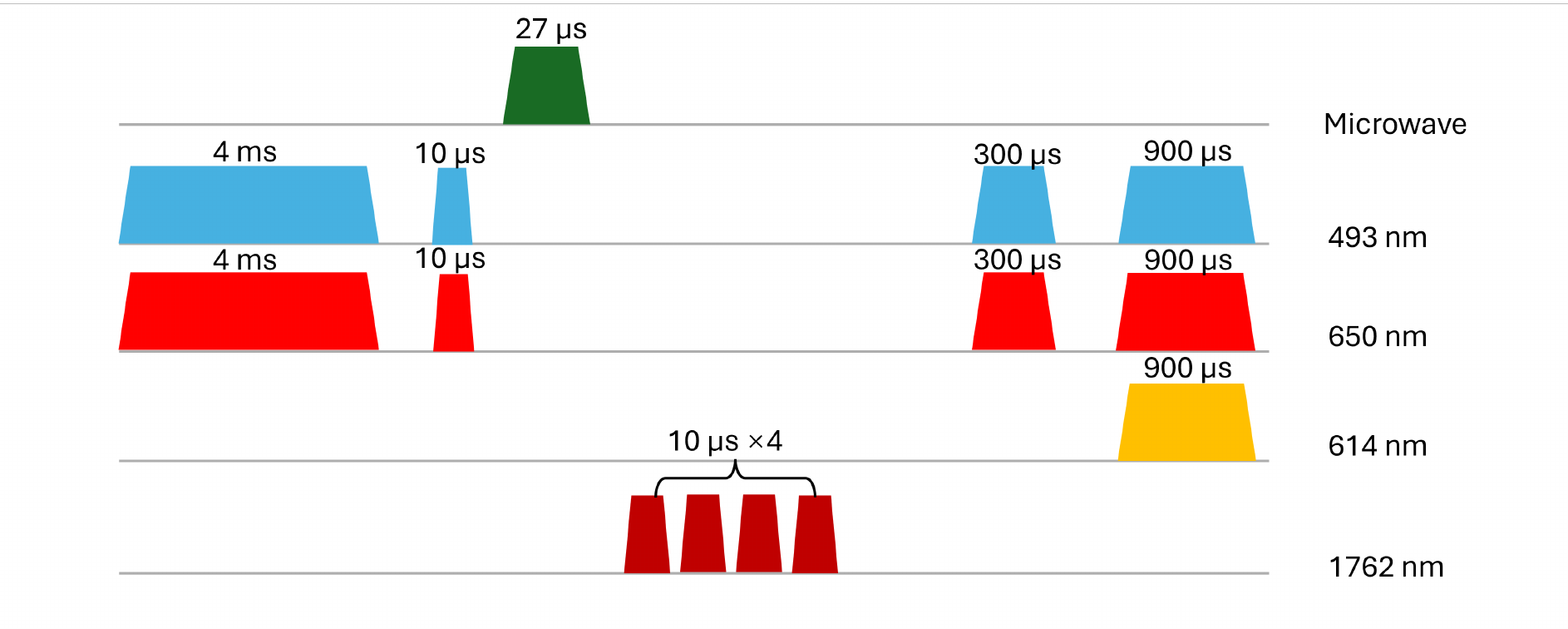}
    \caption{Timing diagram of the SPAM measurement.}
    \label{fig:Sequence}
\end{figure}

For preparation into $|1\rangle$, microwave pulses are gated by two TTL-controlled Fairview FMSW6234 SPST switches positioned between the microwave synthesizer and the preamplifier. 
During $1762\,\mathrm{nm}$ shelving, the global AOM is enabled, and individual pulses are gated by two TTL signals controlling the RF drive to the EOM. 
For deshelving, TTL signals enable the $614\,\mathrm{nm}$ beam AOM together with the $493\,\mathrm{nm}$ and $650\,\mathrm{nm}$ cooling-beam AOMs. The complete experimental sequence is shown in Fig.~\ref{fig:Sequence}.

\subsection{State preparation optimization}
\label{sec:state_prep}

\begin{figure*}
    \centering   \includegraphics[width=0.5\linewidth]{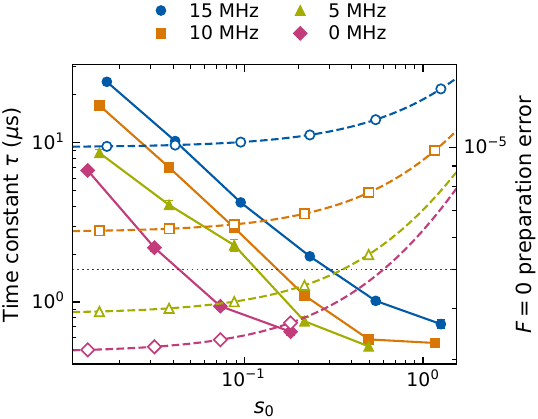}
    \caption{
    Optical-pumping time constants and modeled preparation errors. Measured: Solid markers (left axis) show the state preparation time constants as a function of beam intensity with different colors marking the optical pumping beam detuning from resonance from $15\,\mathrm{MHz}$ red detuned to $0\,\mathrm{MHz}$. Calculated: Open markers (right axis) show the calculated state preparation error based on the optical-pumping beam intensity and detuning. Dashed line marks the calculated state preparation error for $13\tau$ pumping time with parameters used in our SPAM measurement.}
    \label{fig:state_prep}
\end{figure*}

Following Doppler cooling, we apply $493\,\mathrm{nm}$ light driving the $6\,{}^{2}\mathrm{P}_{1/2}^o$, $F^{\prime}=1$ $\leftarrow$ $6\,{}^{2}\mathrm{S}_{1/2}$, $F=1$  transition, together with $650\,\mathrm{nm}$ repumping light. Repeated excitation and spontaneous emission transfer population from $F=1$ into $F=0$. The $\ket{0}$ population as a function of pumping duration can be described by an exponential function. The time constant $\tau$ of the exponential evolution measured from experiment characterizes the optical pumping timescale. At fixed detuning, stronger pumping light speeds up optical pumping but also increases errors from off-resonant scattering, as shown in Fig.~\ref{fig:state_prep}. Tuning the light closer to resonance enables faster optical pumping at lower intensity and yields a smaller steady-state error at the same intensity.

For an exponential function, a pumping duration of $13\tau$ reduces the initial population to a fraction $e^{-13}=2.3\times10^{-6}$ (if off-resonant excitation is ignored, this is what the population will be), leaving a residual error mainly contributed by off-resonant excitation. We evaluate the pumping errors due to off-resonant excitation at this duration in Fig.~\ref{fig:state_prep} (see Sec.~\ref{sec:state_prep_expression}).

Based on this, in our SPAM measurement, we chose the optical pumping time to be $t_{\mathrm{OP}}=10~\rm{\upmu s}$ with the laser parked on resonance at the $6\,{}^{2}\mathrm{P}_{1/2}^o,F'=1\leftarrow6\,{}^{2}\mathrm{S}_{1/2},F=1$ transition. The state preparation fidelity could be further improved with lower intensity at the cost of a longer preparation time.

For barium isotopes with higher nuclear spin ($I>1/2$), preparing a particular hyperfine clock state is generally more involved than for $^{133}\mathrm{Ba}^{+}$ ($I=1/2$). Unlike $^{133}\mathrm{Ba}^{+}$, whose $F=0$ ground state contains only a single Zeeman sublevel, these isotopes have multiple Zeeman sublevels in both ground-state hyperfine manifolds, requiring additional state-selective pulses for initialization.

\subsection{1762$\,\mathbf{nm}$ shelving optimization}
\label{sec:shelving}

\begin{figure*}
    \centering   \includegraphics[width=0.8\linewidth]{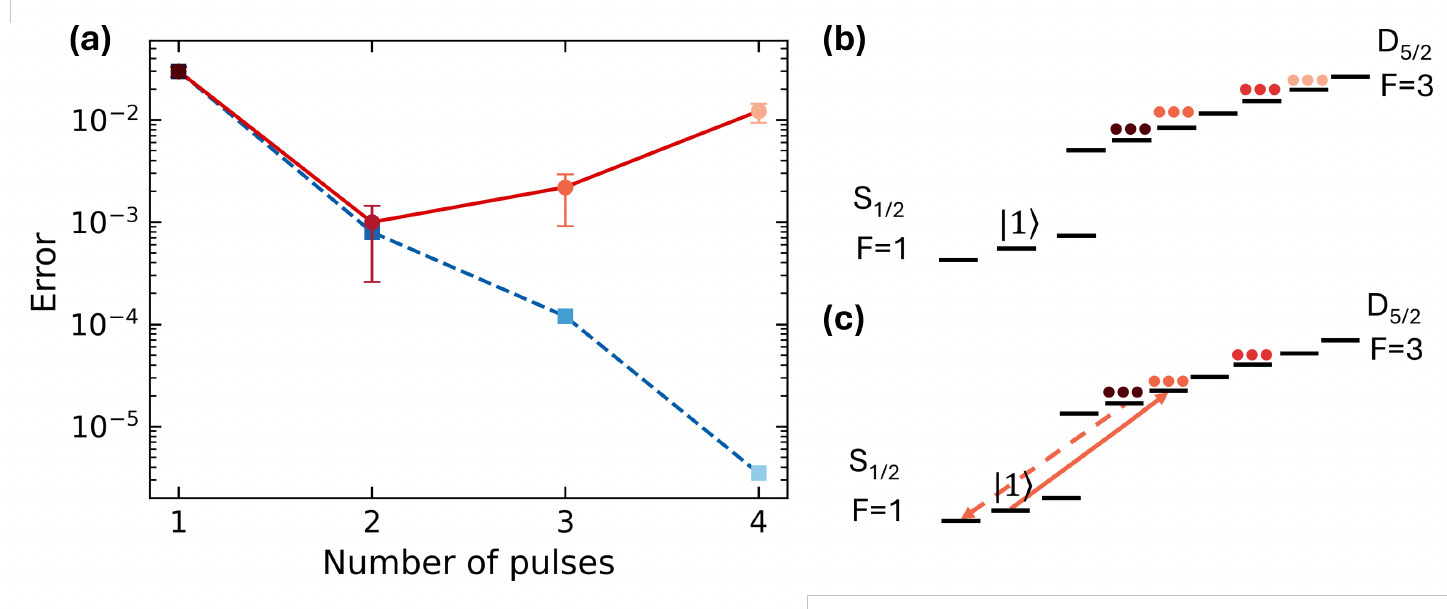}
    \caption{Accidental deshelving during multipulse shelving.
    (a) Shelving error as a function of pulse number for the scheme shown in (b). Circles show experimental results when accidental deshelving is not avoided, and squares show predictions obtained by multiplying the individual single-pulse errors. 
    (b) Shelving scheme transferring population from $\lvert 1\rangle$ to the $m_F=\pm1,\pm2$ Zeeman sublevels of the $5\,{}^2\mathrm{D}_{5/2}(F=3)$ manifold. Colored markers identify the target shelving state of each pulse, with colors matching those in (a).
    (c) A subsequent pulse transfers residual population from $\lvert 1\rangle$ to another shelving state (solid arrow), while also transferring previously shelved population back to the $6\,{}^2\mathrm{S}_{1/2}$ manifold (dashed arrow).}
    \label{fig:accidental_deshelving}
\end{figure*}

The $1762\,\mathrm{nm}$ cabinet shelving pulses coherently transfer population to selected states, which must be carefully chosen to suppress crosstalk between successive pulses. The choice of shelving states is critical, as certain Zeeman sublevels introduce crosstalk between successive $1762\,\mathrm{nm}$ cabinet shelving pulses. 
For example, when the $m_F=\pm1,\pm2$ sublevels of the $5\,{}^{2}\mathrm{D}_{5/2}(F=3)$ manifold are used, as shown in Fig.~\ref{fig:accidental_deshelving}(b), the similar Zeeman splittings of the $6\,{}^{2}\mathrm{S}_{1/2}(F=1)$ and $5\,{}^{2}\mathrm{D}_{5/2}(F=3)$ manifolds allow subsequent pulses to transfer shelved population back to the $6\,{}^{2}\mathrm{S}_{1/2}(F=1,m_F=\pm1)$ sublevels, as shown in Fig.~\ref{fig:accidental_deshelving}(c). 
Consequently, the measured shelving error increases after the second pulse, rather than continuing to decrease as predicted by the product of the individual pulse errors, as shown in Fig.~\ref{fig:accidental_deshelving}(a). We therefore adopt the shelving scheme described in the main text, using the $m_F=\pm2$ sublevels of both the $5\,{}^{2}\mathrm{D}_{5/2}(F=2)$ and $5\,{}^{2}\mathrm{D}_{5/2}(F=3)$ manifolds to avoid these near-degenerate transitions and suppress accidental deshelving.

After selecting the shelving states, we optimize the duration of each cabinet shelving pulse to account for the motional-state dependence of the $1762\,\mathrm{nm}$ electric-quadrupole ($E2$) carrier Rabi frequency. For the $1762\,\mathrm{nm}$ beam aligned with a principal motional axis, we approximate the carrier Rabi frequency to the first nontrivial order as $\Omega_{n}=\Omega_{0} L_n(\eta^2)$, where $n$ is the motional quantum number, $\Omega_n$ is the resonant Rabi frequency with phonon number $n$, $L_n$ is the ordinary Laguerre polynomial, $\Omega_0$ is the ground-state carrier resonant Rabi frequency, and $\eta$ is the Lamb-Dicke parameter, which is 0.016 in the experiment. Consequently, different motional states have different optimal transfer times.

We model the population remaining unshelved in motional state $n$ after pulse $i$ ($i=1,2,3,4$) as $p_i(n)$, with the initial population $p_0(n)$ given by the initial thermal population of motional state $n$. The population evolves according to $p_i(n)=p_{i-1}(n)\cos^2(\Omega_{i,n}t_i/2)$, where $t_i$ and $\Omega_{i,n}$ are the duration and motional-state-dependent Rabi frequency of pulse $i$, respectively. The predicted shelving infidelity after four pulses is $\epsilon_{\mathrm{sh}}=\sum_n p_4(n)$. This model assumes that each carrier pulse preserves $n$, changes in motional occupation between pulses are negligible, and subsequent pulses do not depopulate previously shelved states.

Because each pulse preferentially transfers population from different motional states, the remaining population is left in a highly nonthermal distribution. Consequently, the optimal durations of subsequent pulses depend on the preceding pulses, and the total shelving infidelity cannot generally be obtained by multiplying independent single-pulse errors. We therefore optimize each pulse sequentially to maximize population transfer from the remaining motional distribution. Compared with independently optimizing each pulse for the initial thermal distribution, this strategy yields lower shelving infidelity.
 
\begin{figure}[htbp]
    \centering   \includegraphics[width=0.5\linewidth]{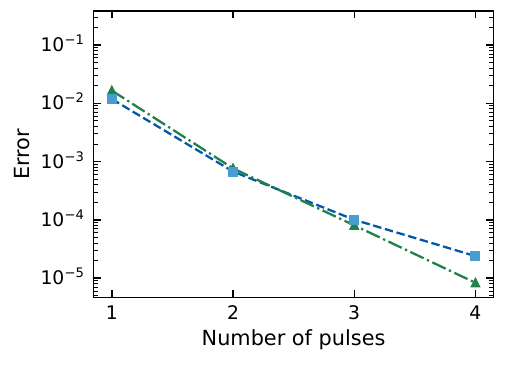}
    \caption{Comparison of calculated sequential (blue) and global (green) optimization. Global optimization yields larger errors at lower pulse counts but outperforms sequential optimization at four pulses.}
    \label{fig:global_optimization}
\end{figure} 

Alternatively, the durations of the four cabinet shelving pulses can be optimized globally: all four are varied together to minimize the population left unshelved after the fourth pulse, rather than fixing each pulse before the next one is optimized.
We describe pulse $i$ ($i=1,\ldots,4$) by its ground-state pulse area
$A_{g,i}\equiv\Omega_{i,0}\,t_i=\pi\,t_i/T_{\pi,i}$, where $t_i$ is its duration and $T_{\pi,i}\equiv\pi/\Omega_{i,0}$ is the $\pi$ time that transition $i$ would have for an ion in the motional ground state.
The optimization minimizes the final residual population,
$\epsilon_{\mathrm{sh}}=\sum_{n=0}^{\infty}p_0(n)\prod_{i=1}^{4}
\cos^2[A_{g,i}L_n(\eta^2)/2]$.
All four multipliers are varied together, initialized at $A_{g,i}=1$, without imposing a fixed total sequence duration. This global optimization therefore allows an individual pulse to leave a larger intermediate population when this improves the final four-pulse result. At the measured ion temperature $T=28\,\mathrm{mK}$, the global optimization yields $(A_{g,1},A_{g,2},A_{g,3},A_{g,4})=(1.81,1.11,1.32,1.02)$ and a final error of $8.3\times10^{-6}$, compared with $2.3\times10^{-5}$ for sequential optimization, corresponding to a $65\%$ reduction, as shown in Fig.~\ref{fig:global_optimization}.

Since we do not have changes in motional Fock index during shelving in our model, the pulses commute and the calculated four-pulse shelving error is independent of the order in which the pulses are applied.  The results of the empirical sequential optimization we performed in the lab was only used in the pulse-order in which they were optimized. 

\subsection{Ion temperature measurement}
\label{sec:tem}
\begin{figure}[htbp]
    \centering   \includegraphics[width=\linewidth]{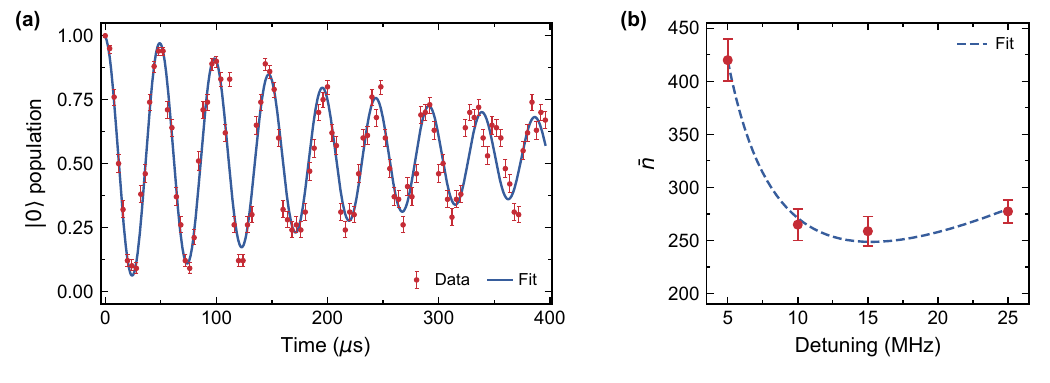}
    \caption{
    (a) Red points show measured $\lvert 0\rangle$ population versus 1762~nm pulse duration at a cooling detuning of $15\,\mathrm{MHz}$. The solid blue curve is a fit to thermally averaged carrier Rabi oscillations. (b) Mean phonon number $\bar{n}$ extracted from the Rabi fits versus 493~nm detuning magnitude $\Delta$. The dashed blue curve is a fit to $\bar{n}=A/\Delta+B\Delta$.}
    \label{fig:temp}
\end{figure}
The temperature of the ion is determined from Rabi oscillations on the narrow $6^2\mathrm{S}_{1/2}\leftrightarrow5^2\mathrm{D}_{5/2}$ quadrupole transition at 1762~nm. 
After Doppler cooling, we apply a resonant 1762~nm pulse of variant duration and measure the population remaining in $\ket{0}$ state by state-dependent fluorescence, as shown in Fig.~\ref{fig:temp}(a). 
A thermal state contains a spread of Rabi frequencies, and the oscillations dephase at a rate set by the mean phonon number $\bar n$: for $\eta^2\bar n\ll1$ the contrast decays as $[1+(\eta^2\bar n\,\Omega_0 t)^2]^{-1/2}$~\cite{Wineland1998,Leibfried2003}. 
We fit the data with \begin{equation} P_{\ket{0}}(t)=1-A\sum_{n}\frac{\bar n^{\,n}}{(\bar n+1)^{n+1}}\sin^2\!\left(\frac{\Omega_n t}{2}\right),\end{equation} where $\bar n$, and the contrast $A$ are free parameters. 
The temperature follows from $T\approx\bar n\hbar\omega/k_{\mathrm B}$. For a cooling-laser detuning of 15~MHz we obtain $\bar n=258(17)$, corresponding to $28(2)$~mK. 
Repeating the measurement for different detunings shows that $\bar n$ is lowest for detunings of 10-15~MHz, as shown in Fig.~\ref{fig:temp}(b).

\subsection{Microwave noise and calibration}
\label{sec:mw}
\begin{figure}[htbp]
    \centering   \includegraphics[width=\linewidth]{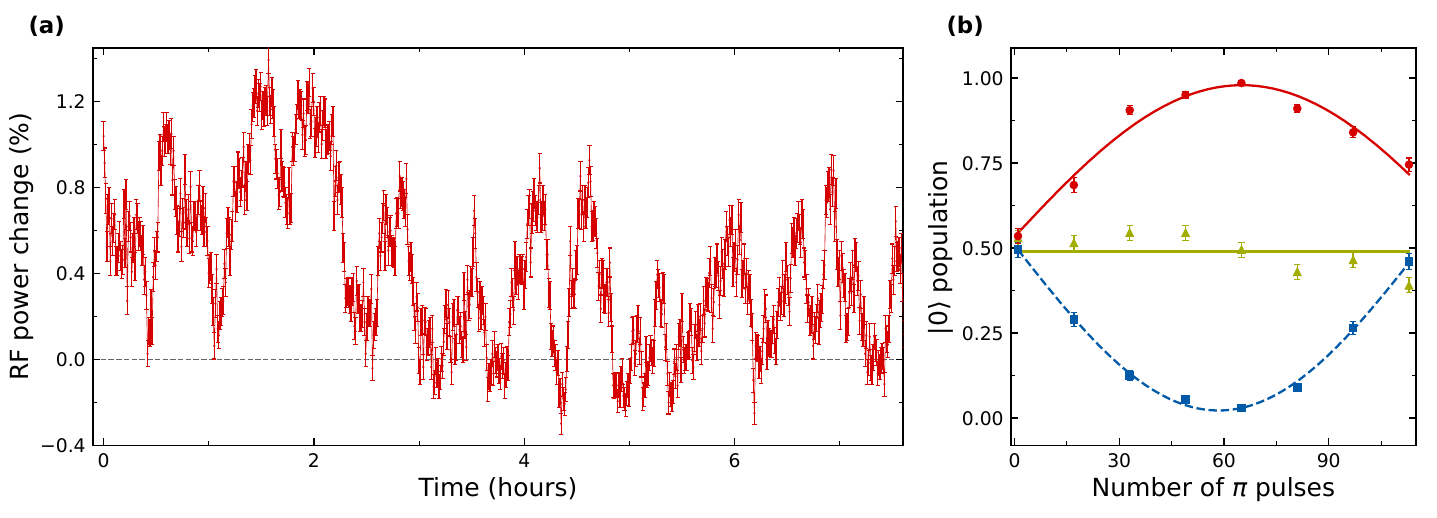}
    \caption{
    Microwave amplitude drift and calibration using a single ${}^{133}\mathrm{Ba}^{+}$ ion. (a) Microwave power drift inferred from sequences of 256 fixed-phase $\pi$ pulses followed by a $\pi/2$ pulse. Each point represents $1{,}000$ trials acquired over approximately $20 \,\mathrm{s}$. (b) Measured $\ket{0}$ population as a function of the number of fixed-phase $\pi$ pulses followed by a $\pi/2$ pulse. Red and blue correspond to microwave power offsets of $+1.5\%$ and $-1.5\%$, respectively, relative to the calibrated setting (green). The ion is initialized in $\ket{0}$ before each sequence.}
    \label{fig:microwave_cal}
\end{figure}
High-fidelity microwave state transfer is essential for preparing one of the two qubit states.
Despite active temperature stabilization of the microwave amplifier and preamplifier, residual fluctuations in the microwave drive amplitude remain difficult to suppress. These fluctuations in the drive power introduce errors in the qubit rotation angle, as the microwave Rabi frequency scales with the square root of the applied microwave power. To estimate the contribution of microwave power fluctuations
to the population-transfer infidelity, we express the microwave
resonant Rabi frequency as
$\Omega=\Omega_{\mu}\sqrt{1+\delta_P}$,
where $\Omega_{\mu}$ is the calibrated resonant Rabi frequency and
$\delta_P=(P-P_0)/P_0$ is the fractional microwave power
deviation. Since the observed power fluctuations occur on
timescales much longer than the microwave pulse duration,
we assume that the microwave amplitude remains constant
during each pulse. For a $\pi$ pulse with duration
$t_{\pi,\mu}=\pi/\Omega_{\mu}$, the population-transfer error due to this power deviation is
\begin{equation}
\epsilon_\pi
= \cos^2\left(
\frac{\pi}{2}\sqrt{1+\delta_P}
\right)
\approx\frac{\pi^2}{16}\delta_P^2,
\label{eq:microwave_transfer_error}
\end{equation}
where this holds for $|\delta_P|\ll 1$. To assess the long-term stability of the microwave drive, we monitored microwave amplitude fluctuations for approximately seven hours using sequences of 256 fixed-phase $\pi$ pulses followed by a $\pi/2$ pulse. The final $\pi/2$ pulse converts the small pulse-area errors
that accumulate over successive $\pi$ pulses into first-order $\lvert 0\rangle$
population changes to provide information about the sign of the error. 
We observed substantial low frequency fluctuations in the inferred microwave power, expressed as percentage change relative to the initial power, as shown in Fig.~\ref{fig:microwave_cal}(a). 

The observed drift is compensated by using sequences with an increasing number of fixed-phase $\pi$ pulses (up to 256), each followed by a $\pi/2$ pulse.
The optimal amplitude is determined by adjusting the drive power until we identify the transition between the opposite-phase population responses associated with over- and under-rotating the qubit state, as shown in Fig.~\ref{fig:microwave_cal}(b). 
At the optimal amplitude, the $\lvert 0\rangle$ population remains near $50\%$, independent of the number of $\pi$ pulses.
\begin{figure}[htbp]
    \centering   \includegraphics[width=0.4\linewidth]{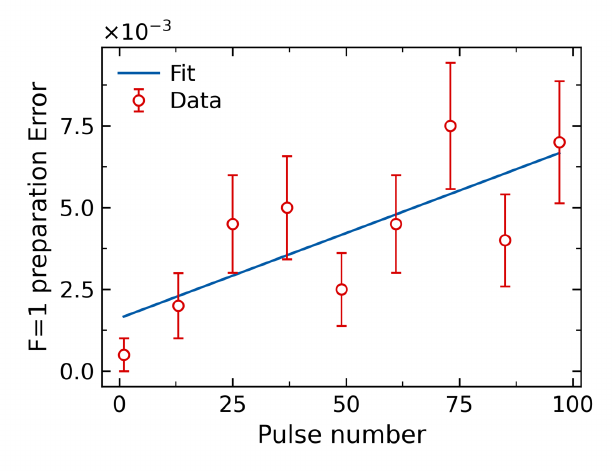}
    \caption{
    Microwave population-transfer error. The ion is initialized in \(\lvert0\rangle\) and driven by a sequence of phase-randomized microwave \(\pi\) pulses calibrated to qubit resonance. The residual \(\lvert 0\rangle\) population for odd sequences is plotted against pulse number. For small errors and low pulse counts, the error varies approximately linearly with the number of pulses, so the data is fit with a straight line. Each point contains over $1{,}000$ trials.}
    \label{fig:mw}
\end{figure}
After calibration, we characterize the state-transfer fidelity using sequences of phase-randomized microwave $\pi$ pulses~\cite{Smith2025,Kelly2014,Nikolov2023}. Ideally, these pulses alternate the population between $\ket{0}$ and $\ket{1}$, with the final state determined by the parity of the pulse
count. 
From the increase in the incorrect-outcome probability with sequence length, we infer a population-transfer error per $\pi$ pulse
of $(5\pm2)\times10^{-5}$, as shown in Fig.~\ref{fig:mw}.
\subsection{Elevator induced magnetic field drift}
\label{sec:elevator}
The magnetic field coil current is stabilized to a relative precision of $5\times10^{-6}$. With the experimental sequence synchronized to the $60\,\mathrm{Hz}$ power line using a Schmitt trigger, the measured line-synchronous modulation of the qubit frequency is below $1\,\mathrm{Hz}$~\cite{ramm_quantum_2014}.
Apart from these factors, we have also found that the ion's SPAM fidelity is correlated with the timing of building elevator operation near the lab. 
A magnetic field sensor below the vacuum chamber records field changes associated with the operation of two Montgomery elevators approximately $8\,\mathrm{m}$ from the trapping optical table. Calling an elevator to the laboratory floor produces a sensor-field shift of $2 \,\mathrm{mG}$ along the quantization axis.  During normal operation, the elevator returns to the ground floor after passengers exit, producing a brief plateau in the magnetic field. In a separate test, we held the elevator at the lab floor for 5 min and observed that the magnetic field increased and plateaued. This observation indicates that the shift arose from the elevator’s presence rather than from a transient current associated with the elevator door opening.

\begin{figure}[htbp]
    \centering
    \includegraphics[width=0.8\linewidth]{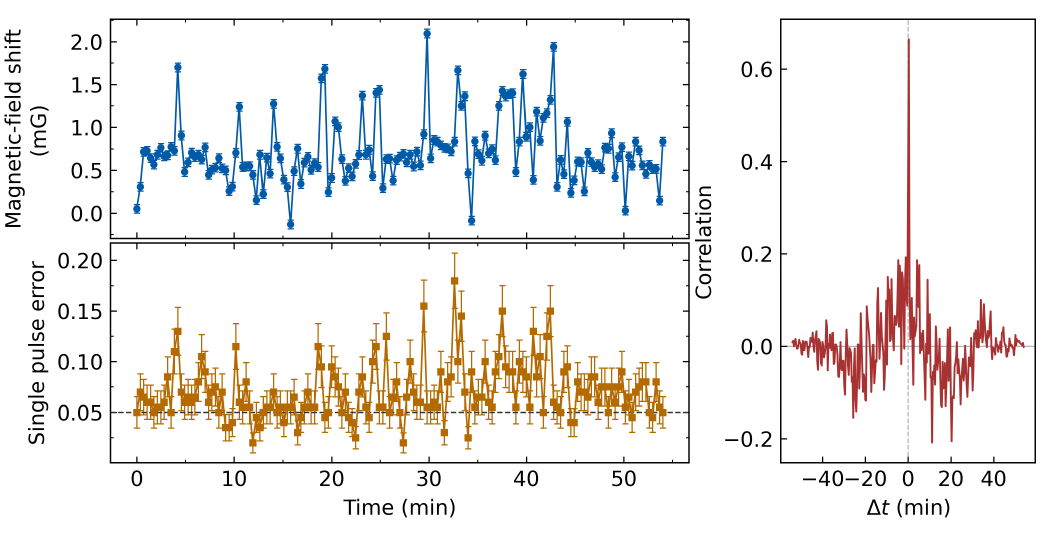}
    \caption{Magnetic field fluctuations and single-pulse shelving errors with a \(^{133}\mathrm{Ba}^+\) ion.
    Left: Time traces of the magnetic field measured along the quantization axis (top) and the single $\pi$ pulse transfer error of 1762$\,\mathrm{nm}$ transition (bottom). The dashed line denotes the transfer error without a magnetic field drift event.
    Right: Correlation between the measured magnetic field and shelving error, suggesting that magnetic field drift contributes appreciably to the error.
    Approximately 50\% of the spikes in the left panel have been confirmed to coincide with elevator arrivals.}
    \label{fig:correlation}
\end{figure}

The observed field changes are accompanied by an increased single-pulse 1762 nm transfer error, as shown in Fig.~\ref{fig:correlation}. 
The average magnetic field was recorded during a 1,000-trial measurement of the single cabinet shelving pulse error. 
A magnetic field drift of $2\,\mathrm{mG}$ could reduce the single-pulse fidelity by as much as $15\%$.
The ground-state clock transition is less sensitive to these changes.
For $^{133}\mathrm{Ba}^{+}$, the ground-state clock transition has a quadratic dependence on the magnetic field of $396\,\mathrm{Hz/G^2}$, giving a local sensitivity of $3.76\,\mathrm{kHz/G}$ at a bias field of $4.75\,\mathrm{G}$, about $700$ times smaller than the $\approx3.0\,\mathrm{MHz/G}$ sensitivity of a Zeeman transition from $\ket{1}$ to $m_F= \pm2$ within the $5\,{}^{2}\mathrm{D}_{5/2} (F=2,3)$ manifold.
We reduce the shelving sensitivity via power broadening the $1762\,\mathrm{nm}$ transition peaks by a factor of $\approx$ 2, and we collect SPAM data when the elevators are idle.
Active magnetic field stabilization could further reduce this error contribution in the future.

\subsection{Cavity}
\label{sec:cavity}
We use a two-mirror Fabry-Perot reference cavity to stabilize both $493\,\mathrm{nm}$ and $650\,\mathrm{nm}$ lasers. 
The cavity is housed in a sealed vacuum chamber, and a piezoelectric actuator controls its length. 
Its free spectral range is approximately $500\,\mathrm{MHz}$, and its finesse at $493\,\mathrm{nm}$ is around 300. 
Dichroic optics combine the $493\,\mathrm{nm}$ and $650\,\mathrm{nm}$ beams at the reference cavity and separate them for detection. We lock the carrier of the $493\,\mathrm{nm}$ beam and an EOM sideband of the $650\,\mathrm{nm}$ beam to cavity resonances. 
For each laser, we detect the light transmitted through the cavity and demodulate the photodetector signal at the modulation frequency of approximately \(15\,\mathrm{MHz}\). The resulting error signal is fed back to the corresponding laser-frequency actuator.
The cavity length and optical frequency offsets are set using the wavemeter reference.

The cavity-referenced feedback is used to suppress rapid frequency excursions of the cooling and repumping lasers that are difficult to correct with the slow, sub-MHz wavemeter-referenced feedback, while the latter compensates for long-term frequency drift. 
This arrangement is intended to maintain the laser frequencies near resonance during environmental disturbances, including pressure fluctuations associated with doors opening in neighboring rooms.

\subsection{Loading efficiency and isotopes}
\label{sec:loading_efficiency}

With the efficient autoionization method developed in Ref.~\cite{Zach2026}, we are able to load a barium ion into our trap every $10\,\mathrm{s}$ by ablation, then using the $413\,\mathrm{nm}$ and $531\,\mathrm{nm}$ beams to excite and remove one electron. 
The isotope of each barium ion loaded into our trap is determined stochastically. 
During loading, we keep the EOM tones for both ${}^{133}\mathrm{Ba}^+$ and ${}^{138}\mathrm{Ba}^+$ ions on so that either isotope can be cooled upon capture.
A \({}^{133}\mathrm{Ba}^+\) ion trapped alongside other ions can be isolated by weakening the trap confinement while applying only the cooling tone resonant with that ion. However, with the source we currently have, less than 2\% of the atoms are \({}^{133}\mathrm{Ba}\). This greatly reduces our \({}^{133}\mathrm{Ba}^+\) loading efficiency.

\subsection{Analytical estimate of state preparation error}
\label{sec:state_prep_expression}

The fundamental limit to the state preparation fidelity arises from off-resonant excitation of the $|6\,{}^{2}\mathrm{S}_{1/2},F=0,m_F=0\rangle$ state. 
The 650 nm repumping beam is applied throughout the preparation pulse. For this estimate, we assume that population entering \(5\mathrm{D_{3/2}}\) returns rapidly to \(6^2\mathrm{S_{1/2}}\) on the optical-pumping timescale and that coherent effects of the repumping beam on the 493 nm excitation are negligible. 
Under these assumptions, we approximate the 493 nm scattering rate for an ion in the addressed ground state by the two-level expression. 
For a two-level transition with resonant Rabi frequency $\Omega$ for 493~nm and detuning $\Delta$, the photon-scattering rate is
\begin{equation}
R_{\mathrm{sc}}(\Delta)=\frac{\Gamma}{2}\frac{s_0}{1+s_0+4\Delta^2/\Gamma^2},
\label{eq:sp_scattering}
\end{equation}
where $\Gamma$ is the $6\,{}^2\mathrm{P}^o_{1/2}$ state's full spontaneous decay rate and $s_0=2|\Omega|^2/\Gamma^2$ is the resonant saturation parameter.

For light with equal-intensity polarization components in the spherical basis of the quantization frame, every allowed $6\,{}^2\mathrm{P}^o_{1/2}\leftarrow 6\,{}^2\mathrm{S}_{1/2}$ transition has equal strength. 
Summing over the allowed polarization components and using $s_0$ to denote the saturation parameter associated with each polarization component before the angular factors, the resonant scattering rate from $F=1$ and the off-resonant scattering rate from $F=0$ are approximated by
\begin{equation}
R_{F=1}^{\mathrm{on}}=\frac{\Gamma}{2}\frac{s_0}{1+s_0}, \qquad
R_{F=0}^{\mathrm{off}}\approx\frac{3\Gamma}{4}
\frac{s_0}
{1+\frac{3}{2}s_0+4\Delta_{\mathrm{hf}}^2/\Gamma^2},
\label{eq:sp_rates}
\end{equation}
where $\Delta_{\mathrm{hf}}$ is the ground-state hyperfine splitting. 
The off-resonant scattering rate remains approximately linear in intensity because $\Delta_{\mathrm{hf}}\gg\Gamma$, whereas the resonant scattering rate saturates with increasing intensity.

Following resonant excitation from $F=1$, spontaneous emission transfers population into $F=0$ with probability $1/3$, whereas off-resonant excitation from $F=0$ transfers population out of the target state with probability $2/3$. Within this reduced rate-equation model, the target-state population therefore obeys
\begin{equation}
\frac{dP_0}{dt}=\frac{R_{F=1}^{\mathrm{on}}}{3}(1-P_0)-\frac{2R_{F=0}^{\mathrm{off}}}{3}P_0.
\label{eq:sp_population}
\end{equation}
Defining $\epsilon(t)=1-P_0(t)$, the solution is
\begin{equation}
\epsilon(t)=\epsilon_{\mathrm{ss}}+[\epsilon(0)-\epsilon_{\mathrm{ss}}]e^{-t/\tau_p},
\label{eq:sp_solution}
\end{equation}
where $\tau_p^{-1}=(R_{F=1}^{\mathrm{on}}+2R_{F=0}^{\mathrm{off}})/3$ and $\epsilon_{\mathrm{ss}}$ is the steady state error. The steady-state error is
\begin{equation}
\begin{split}
\epsilon_{\mathrm{ss}}
&=\frac{2R_{F=0}^{\mathrm{off}}}{R_{F=1}^{\mathrm{on}}+2R_{F=0}^{\mathrm{off}}}\\
&\approx\frac{3\Gamma^2(1+s_0)}{4\Delta_{\mathrm{hf}}^2+\Gamma^2(4+\frac{9}{2}s_0)}\\
&=3.3\times10^{-6},
\end{split}
\label{eq:sp_floor}
\end{equation}
where the numerical estimate uses $s_0=0.07$.
After $10\,\upmu\mathrm{s}$ of state preparation, the exponential term
contributes an additional $2.3\times10^{-6}$, bringing the
estimated total preparation error to $5.6\times10^{-6}$.

\subsection{Time tagging analysis}
\label{sec:time_tag}
To investigate whether spontaneous decay from the $5\,{}^{2}\mathrm{D}_{5/2}$ state contributes to intermediate-count readout errors, we examine the photon arrival records during the $300\,\upmu\mathrm{s}$ detection window. Such decay would produce a transition from background counts to sustained fluorescence. 
The time-resolved maximum-likelihood method exploits this temporal information by comparing the likelihoods of the measured count sequence for initially shelved and unshelved ions~\cite{Myerson2008}. 
The initial state is assigned according to the greater likelihood. 
For the two error events with $N=17$ and $N=19$, the photon counts show no resolved shelved-to-unshelved transition. The likelihood analysis shows that their unshelved state probabilities are both $>0.99$.
Among all $\ket{1}$ preparations misidentified as bright by the discriminator analysis, we observe no obvious $5\,{}^{2}\mathrm{D}_{5/2}$ spontaneous decay, even despite the low total counts of these two examples.
\begin{figure*}[htbp]
    \centering   \includegraphics[width=0.5\linewidth]{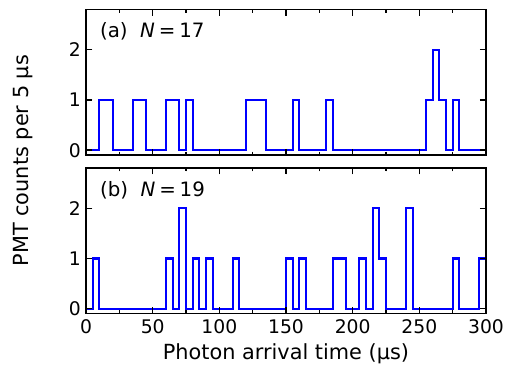}
    \caption{Time-tagged fluorescence for two SPAM errors with intermediate photon counts for intended \(\ket{1}\) (shelved) state preparations in Fig.~\ref{fig:SPAM}. The photomultiplier tube recorded (a) $N=17$ and (b) $N=19$ photons during a $300\,\upmu\mathrm{s}$ detection window. Counts are shown in $5\,\upmu\mathrm{s}$ bins. Neither trace shows the sustained increase in count rate expected for a shelved-to-unshelved transition following spontaneous decay from the $5\,{}^{2}\mathrm{D}_{5/2}$ state.}
    \label{fig:time_tag}
\end{figure*}
\end{document}